\documentclass[a4paper,fleqn]{cas-sc}

\usepackage[authoryear]{natbib}
\usepackage{gensymb}
\graphicspath{{figures/}}

\ExplSyntaxOn
\bool_gset_true:N \g_stm_nologo_bool
\ExplSyntaxOff

\begin{document}
\let\WriteBookmarks\relax
\def\floatpagepagefraction{1}
\def\textpagefraction{.001}

\shorttitle{Solar radio burst observations: first results from Uzbekistan CALLISTO}
\shortauthors{D. Pulatov et al.}

\title [mode = title]{Solar radio burst observations: first results from Uzbekistan CALLISTO}

\author[1]{Diyorbek Pulatov}
\cormark[1]
\ead{diyorbekpolatov2002@gmail.com}

\author[1]{Zavkiddin Mirtoshev}
\cormark[1]
\ead{zmirtoshev@samdu.uz}

\author[2]{Nandita Srivastava}
\cormark[1]
\ead{nandita@prl.res.in}

\author[3]{Nat Gopalswamy}

\author[1,4]{Mirabbos Mirkamalov}

\author[5]{Christian Monstein}

\affiliation[1]{organization={Department of Nuclear Physics and Astronomy, Samarkand State University},
            city={Samarkand},
            postcode={140104},
            country={Uzbekistan}}

\affiliation[2]{organization={Udaipur Solar Observatory, Physical Research Laboratory},
            city={Udaipur},
            postcode={313001},
            country={India}}

\affiliation[3]{organization={NASA Goddard Space Flight Center},
            city={Greenbelt},
            postcode={MD 20771},
            country={USA}}

\affiliation[4]{organization={CAS Key Laboratory of Geospace Environment, Department of Geophysics and Planetary Sciences, University of Science and Technology of China},
            city={Hefei},
            postcode={230026},
            country={People's Republic of China}}

\affiliation[5]{organization={Istituto ricerche solari Aldo e Cele Dacc\`o (IRSOL), Universit\`a della Svizzera Italiana},
            city={Locarno},
            postcode={CH-6605},
            country={Switzerland}}

\cortext[1]{Corresponding authors.}

\begin{abstract}
The Compound Astronomical Low-frequency Low-cost Instrument for Spectroscopy and Transportable Observatory (CALLISTO) spectrometer at Samarkand State University, Uzbekistan, was installed during the Committee on Space Research (COSPAR) Capacity Building Workshop in August 2024 and expands solar radio observations in Central Asia (CA). This study presents the station’s first scientific results through a type II radio burst recorded on August 30, 2024, between 12:21 and 12:26 UT. The event was associated with an M3.9 solar flare in NOAA active region 13806 (S12E55) and a partial-halo coronal mass ejection (CME). The type II burst consists of a harmonic lane split into two bands with a frequency ratio of 1.24--1.28 and the fundamental of its upper band, which drift continuously from 12:21:45 to 12:25:25 UT. For a 2.75-fold Newkirk density model these lanes give shock speeds of 687--790 km/s, and a short fundamental lane at the start of the burst gives $950 \pm 142$ km/s. These speeds are comparable to the speeds of the CME and of the shock front observed in EUV. Extreme Ultraviolet Imager (EUVI) images from the Solar TErrestrial RElations Observatory Ahead (STEREO-A) place the shock front at $\sim$1.44 R$_\odot$ at the burst onset, and coronagraph images show that the CME erupted between two streamers and that its southern flank approached the southern streamer during the burst. These results suggest that the type II burst was produced by the CME-driven shock and demonstrate that the Uzbekistan CALLISTO station provides reliable solar radio observations for space weather research in CA.
\end{abstract}


\maketitle

\section{INTRODUCTION}
\label{sec1}
The Sun produces major space weather events, such as solar flares and coronal mass ejections (CMEs). These events are often associated with accelerated electrons, which in turn produce solar radio bursts (SRBs) and can be used for real-time space weather forecasting \citep{white2007}. SRBs originate from the solar corona and are characterized by intense emission in a broad radio frequency range, depending on the type of SRBs \citep{Raulin2005}. SRBs are divided into five classes (I–V) based on their evolution in the dynamic spectrum \citep[][]{gopalswamy2004, gopalswamy2011, Ratcliffe2014, Mercier2015, Kumari2017, Morosan2020}. Of these, type II bursts carry information on CME-driven shocks and the density distribution of the corona. Type II bursts are generated primarily by excitation of plasma waves by accelerated electrons in CMEs driven coronal shocks \citep{Holman1983, gopalswamy2005}. Plasma waves are converted into electromagnetic waves observed as type II bursts through the mechanism of plasma emission \citep{ginzburg1958, Cane1987}. \citet{Gopalswamy2013} reported that type II SRBs in the metric wavelength domain are produced when the underlying magnetohydrodynamic (MHD) shocks form within a solar radius above the surface. These bursts typically exhibit a fundamental-harmonic (F-H) structure, where the fundamental (F) component is emitted at the local plasma frequency ($f_p$) and the harmonic (H) at approximately twice that frequency \citep[$2f_p$:][]{Gopalswamy2009b}. The F-H pair appears as slowly drifting bands in dynamic spectra, reflecting the outward motion of the shock through decreasing coronal plasma densities.

In the dynamic spectrum of a type II burst, the fundamental and harmonic lanes appear as two parallel lanes. The two lanes are due to plasma emission at the fundamental plasma frequency and its harmonic (twice the plasma frequency). The fundamental and harmonic components can be further split into two emission bands. In this case, it is thought that the emission comes from ahead of and behind the shock \citep{Smerd1974, Vrsnak2001}. Some events show multiple type II bursts and are associated with a shock passing through different coronal structures \citep{Mancuso2004, Feng2012}. Because the spatial observations of CMEs and type II bursts did not align, \citet{cho2008} concluded that type II bursts may originate in the CME flank and streamer interaction region. \citet{cho2011} investigated multiple type II bursts using Sun–Earth Connection Coronal and Heliospheric Investigation (SECCHI) on board Solar TErrestrial RElations Observatory (STEREO) observations and compared their kinematics with the associated CMEs that occurred near the burst time. They found close temporal and height correlations between the CME front and the first type II burst and between the CME-streamer interaction and the second type II burst.

The installation of the Compound Astronomical Low-frequency Low-cost Instrument for Spectroscopy and Transportable Observatory (CALLISTO) in Uzbekistan will expand the global CALLISTO network \citep{Benz2005, Monstein2023} by covering data gaps, especially in the Central Asia (CA). The user-friendly design and simple operation of CALLISTO encourage hands-on training for students and researchers of higher education institutions and analysis of data in solar physics and radio astronomy using tools such as Python or Interactive Data Language (IDL). This initiative is also aligned with international programs such as the International Space Weather Initiative (ISWI) and the UN efforts to build scientific infrastructure in developing regions. Because CALLISTO spectrometers are not absolutely calibrated and every site has its own radio interference environment, the record of a new station has to be verified against an established instrument before its data can be used for scientific studies. The Observations Radio pour FEDOME et l'\'Etude des Eruptions Solaires (ORFEES) spectrograph \citep{Hamini2021}, which provides flux-calibrated spectra at 144--1004 MHz, overlaps in time and frequency with the Uzbekistan station and is well suited for this purpose.

This paper is structured as follows. In Section \ref{sec:2} we describe the technical parameters and operational configuration of the CALLISTO spectrometer installed in Samarkand, Uzbekistan. Section \ref{sec:3} describes the first type II radio burst recorded by the station on August 30, 2024. We combine CALLISTO data with ORFEES spectrographic data and investigate the type II radio burst and its associated CME features through STEREO-A and Solar and Heliospheric Observatory (SOHO) observations. The discussion and conclusions are presented in Section \ref{sec:5}.

\section{UZBEKISTAN CALLISTO SPECIFICATION}
\label{sec:2}
\begin{figure}[!ht]
    \centering
    \includegraphics[width=1 \textwidth]{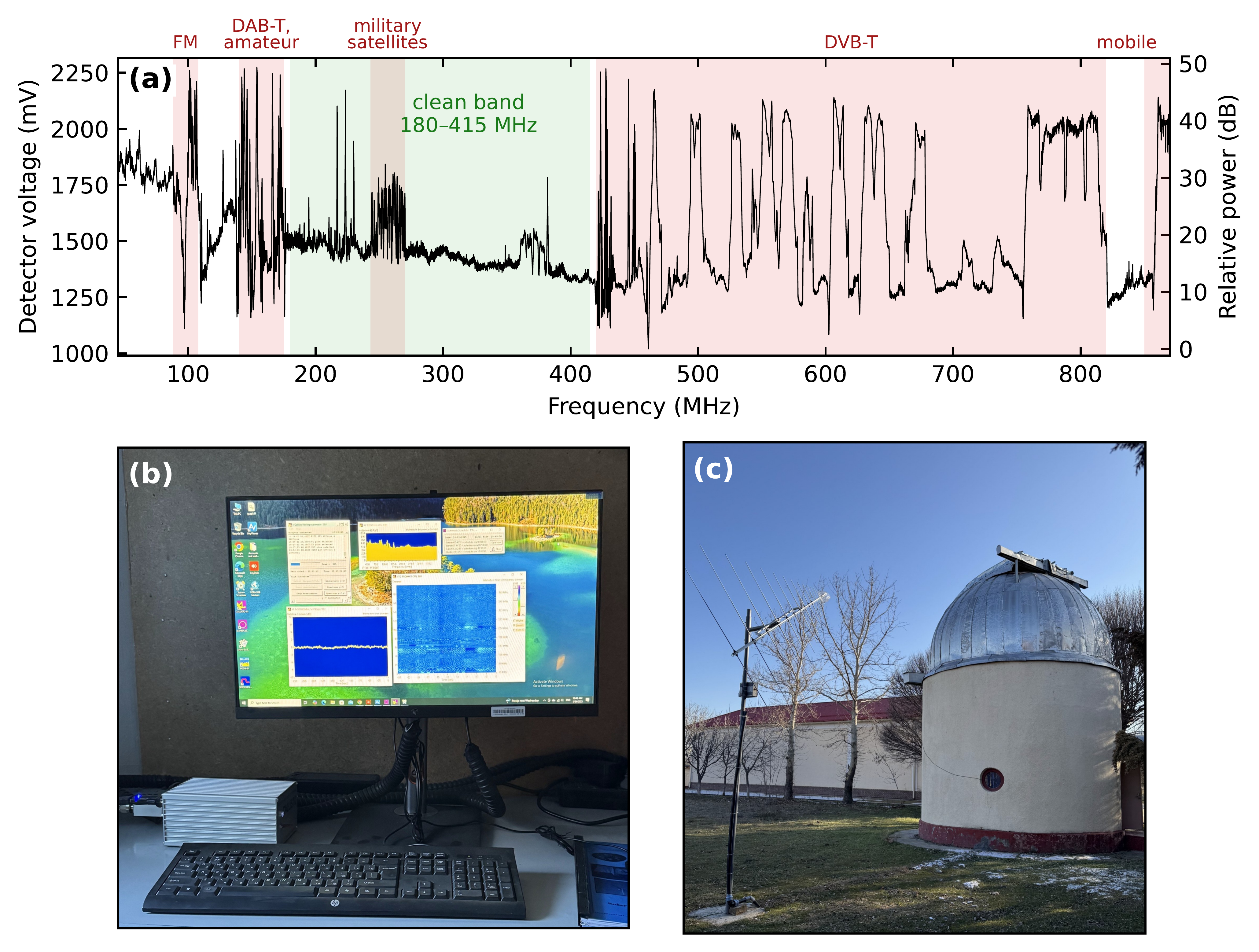}
    \caption{(a) Spectral overview recorded on August 30, 2024 at 14:30 UT over the full tuner range (45--870 MHz): measured detector voltage (left axis) and relative power (right axis, nominal detector slope 25.4 mV dB$^{-1}$, 0 dB at the lowest measured level). Red color marks the interference bands (FM, DAB-T and amateur radio, military satellites, DVB-T, mobile communication) and green marks the comparatively clean band 180--415 MHz. Daily observations use 200 channels between 45 and 417 MHz. (b) The CALLISTO receiver in the control room. (c) The LPDA together with the LNA mounted on a steel pole north of the observatory.}
    \label{fig:1}
\end{figure}

The Uzbekistan CALLISTO system was installed at the Nuclear Physics and Astronomy Laboratory of Samarkand State University during the COSPAR Capacity Building Workshop (CBW) (August 19--30, 2024). The antenna is installed at N39\texorpdfstring{\degree}{°}, E66\texorpdfstring{\degree}{°} to cover the data gap in solar radio observations, especially in the CA region. The CALLISTO system includes a Create CLP-5130-1N VHF/UHF Log Periodic Dipole Antenna (LPDA), a frequency-agile heterodyne receiver, a low-noise amplifier (LNA), a power supply, and a standard Windows-based computer. Uzbekistan CALLISTO operates within the frequency range of 45–417 MHz and is part of the e-CALLISTO network \citep{Benz2009,Monstein2023}. LPDAs have been used to observe broadband high-power spectrum solar radio data \citep{Hamidi2012}. The LPDA elements in Samarkand are designed to receive signals in the 45-1300 MHz frequency range. Fig. \ref{fig:1}a shows the external Radio Frequency Interference (RFI) environment from a spectral overview of the full tuner range (45--870 MHz) but routine observations use 200 channels between 45 and 417 MHz. From this figure we see that the relatively clean spectral band 180--415 MHz is suitable for radio astronomy and solar radio burst observations. The main interference sources in Fig. \ref{fig:1}a are frequency modulation (FM) broadcasting (88--108 MHz), amateur radio and terrestrial digital audio broadcasting (DAB-T) (140--175 MHz), military satellites (243--270 MHz), terrestrial digital video broadcasting (DVB-T) (420--820 MHz) and mobile communication (850--870 MHz). Fig. \ref{fig:1}b depicts the appearance of the CALLISTO system in the control room. Fig. \ref{fig:1}c shows the LPDA together with the LNA mounted on a steel pole north of the observatory. The height of the antenna clamp can be moved up and down to access the antenna for maintenance and testing purposes. The antenna is vertically polarized to cover as much observation time as possible without an automatic tracking system. The antenna beam size is much larger in the magnetic plane, of the order of 120\texorpdfstring{\degree}{°}, covering about 8 hours of observation time while in the electric plane it is of the order of 65\texorpdfstring{\degree}{°}. Therefore, the antenna elevation angle must be manually adjusted $\sim$4 times a year, following the elevation of the Sun. Pointing direction is adjusted to the meridian transit of the Sun at noon. A coaxial cable is fed underground to the control room located in the observatory, seen in the background.

\section{RADIO BURST OBSERVATIONS FROM UZBEKISTAN CALLISTO}
\label{sec:3}

\subsection{\texorpdfstring{Radio observations and instrument verification}{Radio observations and instrument verification}}
\label{sec:3.1}
\begin{figure}[!ht]
    \centering
    \includegraphics[width=1 \linewidth]{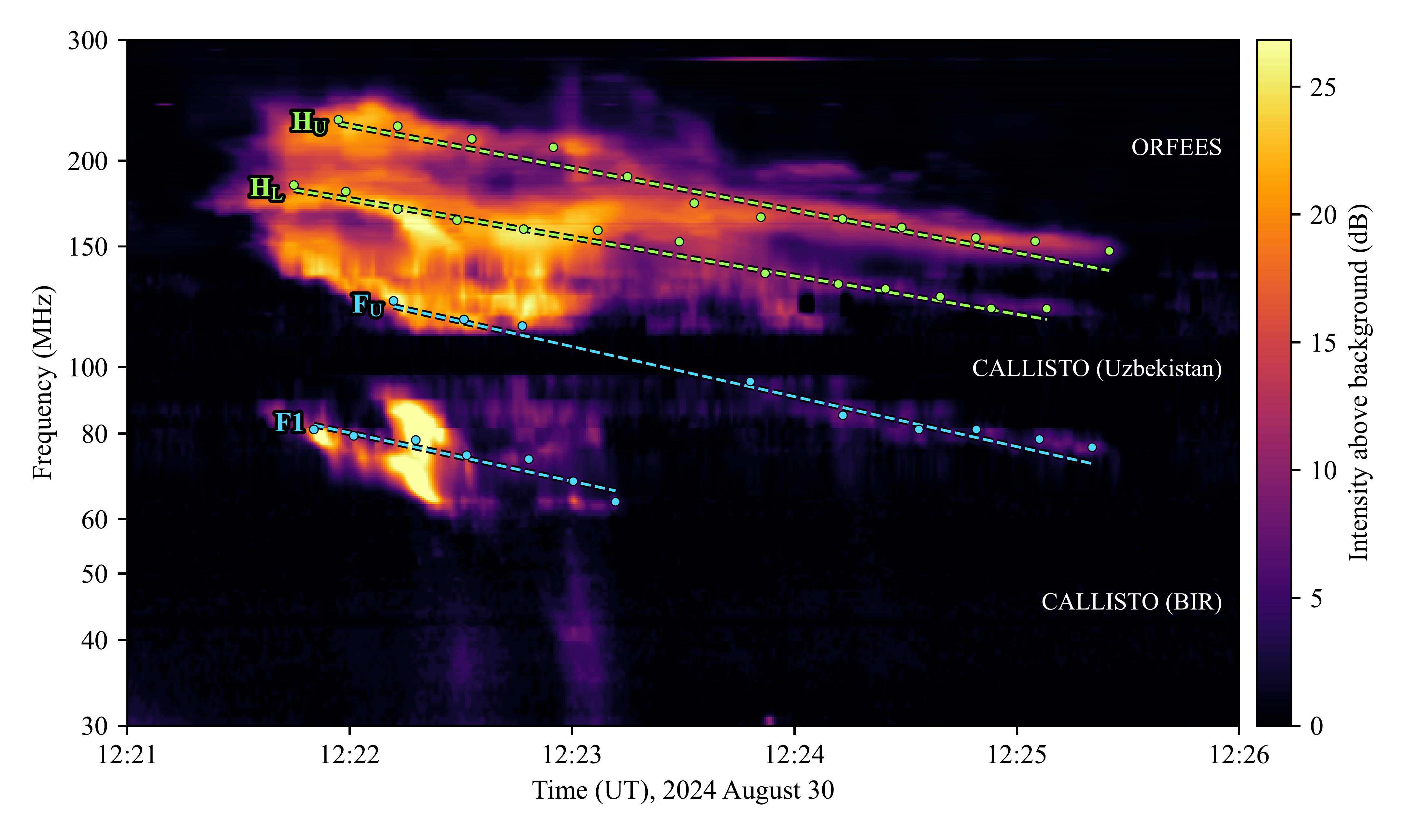}
    \caption{Combined dynamic spectrum of the type II burst on August 30, 2024, 12:21--12:26 UT: CALLISTO BIR (30--68 MHz), CALLISTO Uzbekistan (68--144 MHz) and ORFEES (144--300 MHz). Points mark the positions and dashed lines their linear fits of the fundamental (F1, F$_\mathrm{U}$) and harmonic (H$_\mathrm{U}$, H$_\mathrm{L}$) emission. H$_\mathrm{U}$ and H$_\mathrm{L}$ are the upper and lower branches of the band-split harmonic lane, and F$_\mathrm{U}$ is the fundamental of H$_\mathrm{U}$. Cyan and green mark the fundamental and harmonic lanes, respectively.}
    \label{fig:3}
\end{figure}

The Uzbekistan CALLISTO instrument recorded its first type II radio burst (\url{https://soleil.i4ds.ch/solarradio/qkl/2024/08/30/UZBEKISTAN_20240830_121500_01.fit.gz.png}) on August 30, 2024 between 12:21 and 12:26 UT. The burst was also recorded by several other CALLISTO stations\footnote{\url{https://soleil.i4ds.ch/solarradio/data/BurstLists/2010-yyyy_Monstein/2024/}}. Fig. \ref{fig:3} shows the dynamic spectrum combined with the ORFEES spectrograph \citep{Hamini2021}, which covers 144--1004 MHz with calibrated flux densities and with the CALLISTO station at BIR (Ireland) below 68 MHz. We use the event with ORFEES spectrograph data in the 144--300 MHz frequency range and the Uzbekistan spectrum data in the 68--144 MHz frequency range. Since the Uzbekistan spectrum records spurious signals below 68 MHz that other stations have not recorded, we use the BIR station in the 30--68 MHz frequency range (Fig. \ref{fig:3}).

The type II burst consists of four lanes (Fig. \ref{fig:3}). The harmonic lane is split into an upper band H$_\mathrm{U}$ (226.5--138.3 MHz) and a lower band H$_\mathrm{L}$ (181.4--117.4 MHz), which run continuously from 12:21:45 to 12:25:25 UT. Their frequency ratio of 1.24--1.28 changes little during the burst and the two bands have nearly the same relative drift rate. The fundamental lane F$_\mathrm{U}$ drifts from 122.6 to 72.3 MHz between 12:22:12 and 12:25:20 UT. Its frequency ratio to H$_\mathrm{U}$ is 1.80--1.94 and its relative drift rate is similar, so F$_\mathrm{U}$ is the fundamental of H$_\mathrm{U}$. Between 12:22:47 and 12:23:48 UT this lane crosses the FM band (88--108 MHz), where the Uzbekistan station has no usable data. A harmonic-to-fundamental frequency ratio somewhat below 2 is common for type II bursts \citep{Wild1954, cho2013, Jha2025}. A short fundamental lane F1 drifts from 82.3 to 66.0 MHz between 12:21:50 and 12:23:12 UT. Its relative drift rate agrees with the other lanes, but its frequency ratio to H$_\mathrm{L}$ (2.18--2.33) is higher than expected for a fundamental--harmonic pair, so its harmonic may be hidden in the intense emission at the start of H$_\mathrm{L}$. This intense emission at the start of the burst, a bright patch at 63--88 MHz near 12:22:15 UT and broad emission at 150--230 MHz between 12:21:45 and 12:23:00 UT, contains the beginning of F1, H$_\mathrm{L}$ and H$_\mathrm{U}$. In the harmonic band its intensity-weighted central frequency drifts about twice as fast as the lanes, which we attribute to brightness variations within the broad emission rather than to the motion of the shock. No fundamental counterpart of H$_\mathrm{L}$ is detected. Each lane was selected from the dynamic spectrum and the frequency drift rate $df/dt$ was obtained from a linear fit (Table \ref{table}).

\begin{table}[!t]
\caption{Parameters of the type II lanes in Fig. \ref{fig:3}: start and end time and frequency (from the linear fit), frequency drift rate, shock speed and source height for a 2.75-fold \citet{Newkirk1961} density model (Section \ref{sec:3.4}). Errors are the 1$\sigma$ uncertainties of the linear fits.}
\label{table}
\centering
\begin{tabular}{cccccccc}
\toprule
\textbf{Lane} & \textbf{\begin{tabular}[c]{@{}c@{}}Start time\\ hh:mm:ss\end{tabular}} & \textbf{\begin{tabular}[c]{@{}c@{}}End time\\ hh:mm:ss\end{tabular}} & \textbf{\begin{tabular}[c]{@{}c@{}}Start freq.\\ {[}MHz{]}\end{tabular}} & \textbf{\begin{tabular}[c]{@{}c@{}}End freq.\\ {[}MHz{]}\end{tabular}} & \textbf{\begin{tabular}[c]{@{}c@{}}df/dt\\ {[}MHz/s{]}\end{tabular}} & \textbf{\begin{tabular}[c]{@{}c@{}}Speed\\ {[}km/s{]}\end{tabular}} & \textbf{\begin{tabular}[c]{@{}c@{}}Height\\ {[}R$_\odot${]}\end{tabular}} \\
\midrule
\textbf{F1} & 12:21:50 & 12:23:12 & 82.3 & 66.0 & $-0.20 \pm 0.03$ & $950 \pm 142$ & 1.51--1.62 \\
\textbf{F$_\mathrm{U}$} & 12:22:12 & 12:25:20 & 122.6 & 72.3 & $-0.27 \pm 0.02$ & $790 \pm 36$ & 1.35--1.57 \\
\textbf{H$_\mathrm{U}$} & 12:21:57 & 12:25:25 & 226.5 & 138.3 & $-0.42 \pm 0.03$ & $687 \pm 43$ & 1.38--1.59 \\
\textbf{H$_\mathrm{L}$} & 12:21:45 & 12:25:08 & 181.4 & 117.4 & $-0.32 \pm 0.01$ & $721 \pm 28$ & 1.47--1.68 \\
\bottomrule
\end{tabular}
\end{table}

\subsection{\texorpdfstring{Flare and Coronal mass ejection}{Flare and Coronal mass ejection}}
\label{sec:3.2}
\begin{figure}[!ht]
    \centering
    \includegraphics[width=1 \textwidth]{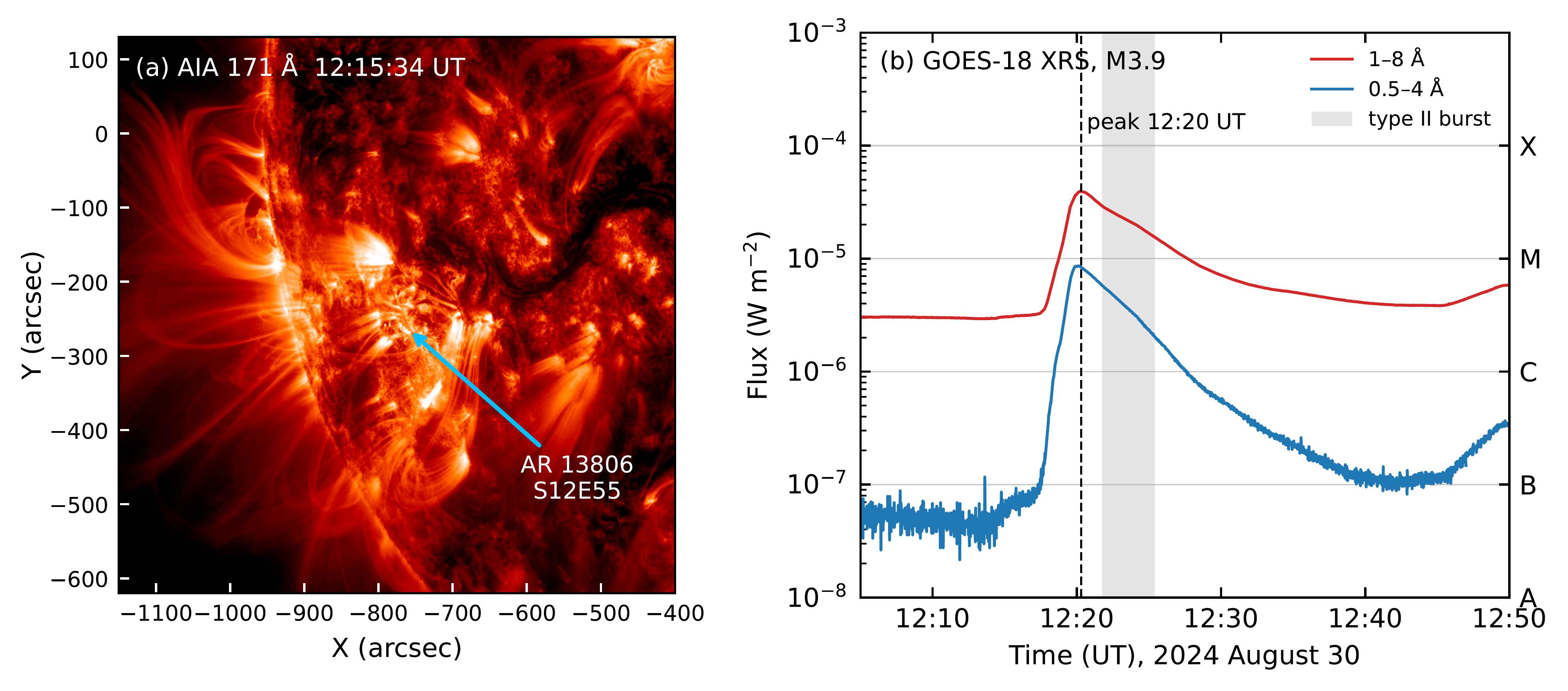}
    \caption{The M3.9 flare in NOAA AR 13806 on August 30, 2024. (a) Solar Dynamics Observatory (SDO) Atmospheric Imaging Assembly (AIA) 171 {\AA} image at 12:15:34 UT. The arrow marks AR 13806 at S12E55. (b) GOES-18 soft X-ray fluxes (1--8 {\AA} and 0.5--4 {\AA}, 1-s data). The dashed line marks the flare peak at 12:20 UT and the grey band the interval of the type II burst (12:21:37--12:25:25 UT).}
    \label{fig:2}
\end{figure}

The type II radio burst was associated with an M3.9 flare observed by the Geostationary Operational Environmental Satellite (GOES-18) in NOAA active region (AR) 13806 located at S12E55 (Fig. \ref{fig:2}a). The 1--8 {\AA} soft X-ray flux increased impulsively after about 12:17 UT, peaked at 12:20 UT and decreased gradually over about half an hour (Fig. \ref{fig:2}b). The associated CME was observed by the Large Angle and Spectrometric Coronagraph (LASCO) on board SOHO as a partial halo with an angular width of 186\degree~and a linear speed of 539 km/s in the Coordinated Data Analysis Workshop (CDAW) catalogue\footnote{\url{https://cdaw.gsfc.nasa.gov/}} \citep{Yashiro2004,Gopalswamy2009a,gopalswamy2024}. STEREO-A \citep{Kaiser2008} was located 24\degree~west of Earth, so the source region was about 79\degree~east of its central meridian and the eruption appeared as a limb event in the EUVI and in the COR1 and COR2 coronagraph images, where the projection effect is small (about 2\%).

\subsection{\texorpdfstring{CME and shock heights}{CME and shock heights}}
\label{sec:3.3}
\begin{figure}[!ht]
    \centering
    \includegraphics[width=1 \linewidth]{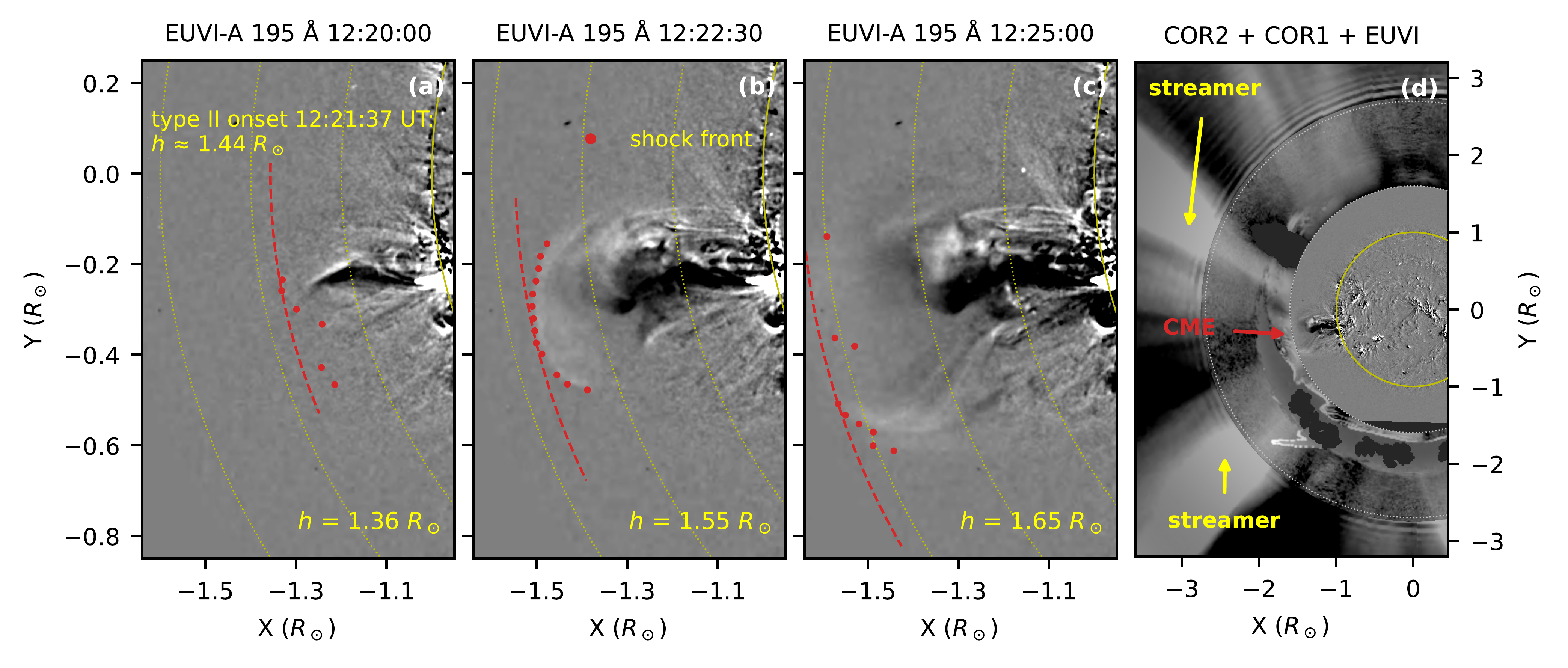}
    \caption{(a)--(c) STEREO-A EUVI 195 {\AA} base-difference images at 12:20:00, 12:22:30 and 12:25:00 UT. The source region is at the east limb as seen from STEREO-A. Red points: shock front traced along radial cuts, dashed line and $h$: leading-edge height. At the type II onset (12:21:37 UT) the shock front was at $h \approx 1.44$ R$_\odot$. (d) STEREO-A COR2 image at 12:23:30 UT (12:23:55 UT at the Earth, during the type II burst) with the COR1 image of 12:26:00 UT between 1.6 and 2.7 R$_\odot$ and the EUVI 195 {\AA} base difference of 12:25:00 UT inside 1.6 R$_\odot$. The dark patches in the COR1 ring are the saturated stray-light region of COR1, which is masked. The CME (red arrow) moves out between two streamers (yellow arrows).}
    \label{fig:4}
\end{figure}

\begin{figure}[!t]
    \centering
    \includegraphics[width=1 \textwidth]{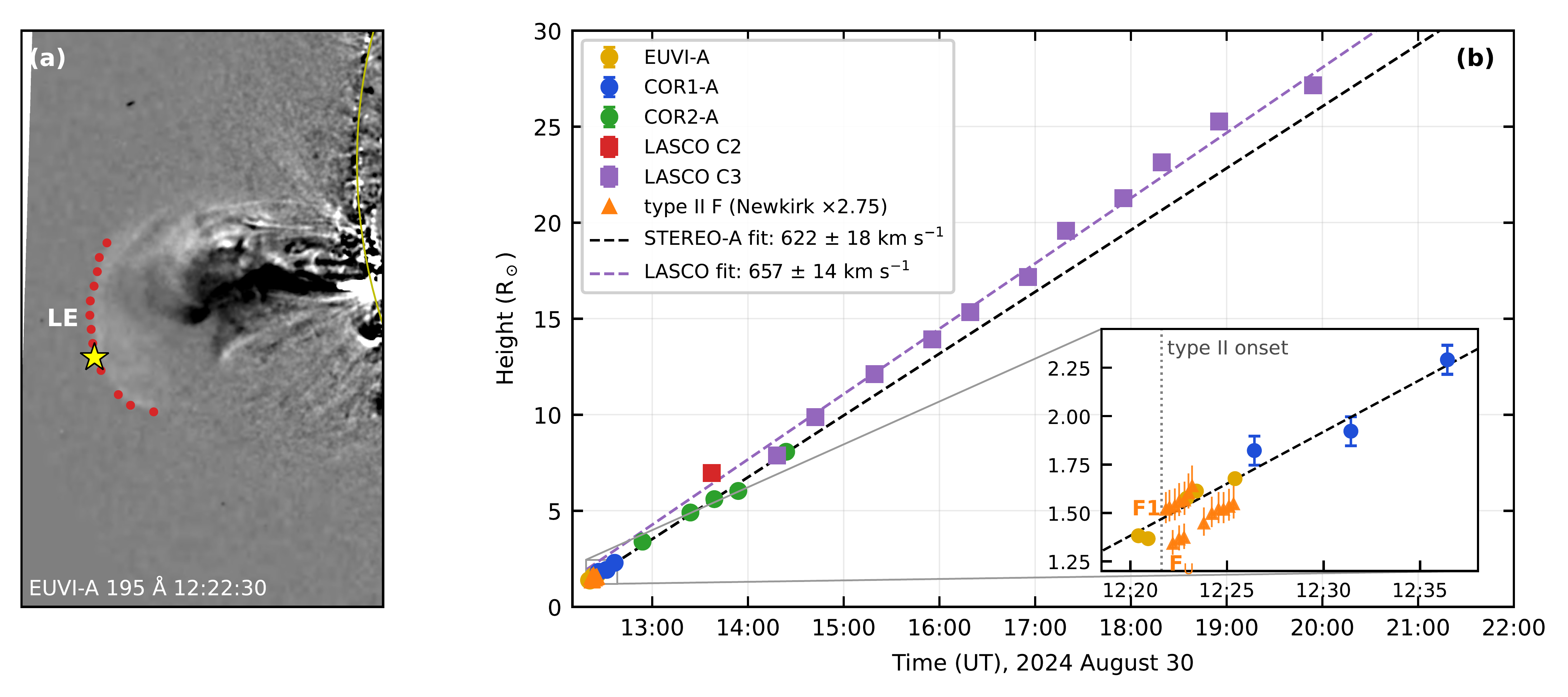}
    \caption{(a) EUVI-A 195 {\AA} image at 12:22:30 UT with the traced shock front (red) and its leading edge (LE, star). (b) Height--time of the CME leading edge from STEREO-A EUVI, COR1 and COR2 (this work, de-projected, with times corrected to the Earth) and SOHO/LASCO C2 and C3 (CDAW catalogue, de-projected by $1/\cos 35\degree$), with linear fits of $622 \pm 18$ km/s (STEREO-A) and $657 \pm 14$ km/s (LASCO). Triangles: source heights of the fundamental type II lanes F1 and F$_\mathrm{U}$ for a 2.75-fold Newkirk model (error bars: two- to four-fold Newkirk).}
    \label{fig:5}
\end{figure}

The shock front was measured in STEREO-A EUVI 195 {\AA} base-difference images (Fig. \ref{fig:4}). Its plane-of-sky height was 1.36, 1.55 and 1.65 R$_\odot$ at 12:20:00, 12:22:30 and 12:25:00 UT. After correcting the STEREO-A times by the 25 s light-travel difference to the Earth, the shock front at the type II onset (12:21:37 UT) was at 1.44 R$_\odot$. The CME leading edge was measured in the same way in the COR1 and COR2 images and the LASCO C2 and C3 heights were taken from the CDAW catalogue (Fig. \ref{fig:5}). In the STEREO-A view the source was at E79, so the projection effect is small, but in the LASCO view it was at E55 and the catalogue heights are projected. We therefore de-projected the LASCO heights by dividing them by $\cos 35\degree$ (a factor of 1.22). Linear fits give $622 \pm 18$ km/s for STEREO-A (EUVI, COR1 and COR2) and $657 \pm 14$ km/s for LASCO.

To identify the coronal structures around the CME, we examined coronagraph images from two vantage points. The STEREO-A COR1 polarized-brightness images, COR2 images (Fig. \ref{fig:4}d) and the SOHO/LASCO C2 images show two streamers, at position angles of about 62--78$^\circ$ and 115--137$^\circ$. Both are seen at the same position angles from STEREO-A and the Earth. The CME erupted into the low-density region between the two streamers. In the EUVI base-difference images the angular extent of the disturbance at 1.3--1.6 R$_\odot$ widened from 92--110$^\circ$ at 12:22:55 UT to 89--116$^\circ$ at 12:25:25 UT. The southern flank of the CME therefore reached the edge of the southern streamer (about 115$^\circ$) during the type II burst (12:21:45--12:25:25 UT), although the 2.5-min cadence of the EUVI images does not allow more precise timing. The northern flank (86--89$^\circ$) stayed about 10$^\circ$ away from the northern streamer until at least 12:30 UT. Density estimates show that if the F$_\mathrm{U}$ source was generated at the shock front ($\sim$1.6 R$_\odot$ at 12:24 UT), it would indicate a density about 1.8 times higher than in the 2.75-fold Newkirk model used for F1 ($N \approx 5.1$ instead of 2.75), and about 2.1 times higher at the start of F$_\mathrm{U}$ at 12:22:12 UT ($N \approx 5.7$). Such densities are not expected ahead of the shock nose and are found only in streamers.

\subsection{\texorpdfstring{Shock speeds from the type II lanes}{Shock speeds from the type II lanes}}

\label{sec:3.4}
The emission frequency $f$ was first converted to the electron density $n_e$ using $f = a \times 8.98\times10^{-3}\sqrt{n_e}$ MHz, where $n_e$ is in cm$^{-3}$ and $a=1$ for the fundamental and $a=2$ for the harmonic lanes. The density was then converted to heliocentric distance $r$ with the \citet{Newkirk1961} model, $n_e = N \times 4.2\times10^{4} \times 10^{4.32/r}$ cm$^{-3}$, where $N$ is the density factor. We use $N = 2.75$, which places the start of the fundamental emission close to the height of the shock front measured in EUVI at the type II onset (Section \ref{sec:3.3}, 1.51 R$_\odot$ for F1 compared with 1.46 R$_\odot$ for the shock front at 12:21:50 UT). The agreement between the radio source and the shock front is therefore an assumption rather than a result. The shock speed of each lane was obtained as the slope of a linear fit to $r(t)$ (Table \ref{table}). The band-split harmonic lane gives $687 \pm 43$ km/s for H$_\mathrm{U}$ and $721 \pm 28$ km/s for H$_\mathrm{L}$, its fundamental F$_\mathrm{U}$ gives $790 \pm 36$ km/s and the short lane F1 gives $950 \pm 142$ km/s.

\section{DISCUSSION AND CONCLUSION}
\label{sec:5}
The CALLISTO system installed at Samarkand State University in Samarkand, Uzbekistan, observed its first type II radio burst during the workshop, and the comparison with the calibrated ORFEES spectrograph shows that the Uzbekistan station correctly reflects the burst.

The type II burst started at 12:21:37 UT, about 1.5 min after the peak of the M3.9 flare, when the shock front observed by STEREO-A/EUVI was at 1.44 R$_\odot$. This is consistent with the heights of shock formation inferred for metric type II bursts by \citet{Gopalswamy2013}. The CME was observed as a partial halo by LASCO (position angle 118\degree, width 186\degree) with a speed of 539 km/s (657 km/s after de-projection) and as a limb event by STEREO-A with a speed of 622 km/s, slightly higher than the speed of the general population of CMEs \citep[$\sim$480 km/s,][]{gopalswamy2006}. The large angular width confirms that CMEs associated with type II radio bursts are generally energetic \citep{Gopalswamy2009b}.

The type II burst consists of a harmonic lane split into an upper band H$_\mathrm{U}$ and a lower band H$_\mathrm{L}$ and of the fundamental lane F$_\mathrm{U}$ of the upper band (Fig. \ref{fig:3}, Table \ref{table}). The two harmonic bands keep a frequency ratio of 1.24--1.28 and nearly the same relative drift rate from 12:21:45 to 12:25:25 UT, and F$_\mathrm{U}$ follows H$_\mathrm{U}$ with a frequency ratio of 1.80--1.94. The emission is therefore continuous, and we regard it as a single band-split type II burst. The lanes give shock speeds of 687--790 km/s for a 2.75-fold Newkirk model, and the short fundamental lane F1 at the start of the burst gives $950 \pm 142$ km/s. These speeds agree within the uncertainties with the speed of the CME (622--657 km/s) and of the shock front observed by EUVI ($778 \pm 121$ km/s), which indicates that the type II burst was produced by the CME-driven shock. The CME erupted into the low-density region between two streamers, and its southern flank approached the southern streamer during the burst (Fig. \ref{fig:4}d). Type II sources are frequently located where shocks propagate into or close to streamers \citep{Mancuso2004}, shock--streamer interaction produces distinct changes in type II spectra \citep{Kong2012, Feng2012}, and \citet{cho2011} found a similar association between a type II burst and the interaction of a CME with a streamer. Finally, the band splitting with a frequency ratio of 1.24--1.28 corresponds to a density jump of 1.54--1.64 across the shock \citep{Smerd1974, Vrsnak2001}. This indicates a weak shock, as expected at a flank.

The main conclusions summarized as follows:
\begin{enumerate}
\item {The CALLISTO station at Samarkand State University has operated since August 22, 2024 and fills the gap of the e-CALLISTO network in CA.}
\item {Its first type II burst, recorded on August 30, 2024, agrees with the simultaneous ORFEES observation in intensity variation, timing and frequency.}
\item The burst consists of a band-split harmonic lane with a frequency ratio of 1.24--1.28 and the fundamental of its upper band, which drift continuously from 12:21:45 to 12:25:25 UT. For a 2.75-fold Newkirk density model they give shock speeds of 687--790 km/s, and a short fundamental lane at the start gives $950 \pm 142$ km/s.
\item The CME erupted between two streamers and its southern flank approached the southern streamer during the burst. The shock speeds from the type II lanes agree with the speeds of the CME and of the EUV shock front, which shows that the burst was produced by the CME-driven shock.
\item {At the type II onset the shock front was at 1.44 R$_\odot$ and the CME moved at 622 km/s (STEREO-A) and 657 km/s (LASCO, de-projected).}
\end{enumerate}

These radio bursts were also recorded by 27 other CALLISTO stations at different latitudes and longitudes. This system installed in Samarkand will solve the problem of the radio observation data gap in the CA region. We believe that the CALLISTO system will be crucial for space weather monitoring and forecasting in the CA region. In the future, we plan to improve the CALLISTO system to reduce external RFI and to investigate the spurious low-frequency response together with the instrument team. We will try to improve the stable operation of the instrument and the reliability of data in recording space weather events.

\section*{Acknowledgments}
The authors thank COSPAR Panel on Capacity Building (PCB) chairman Dr.~Carlos Gabriel for his great help in securing COSPAR funding for the spectrometer, with the support of the International Space Weather Initiative (ISWI). The system's installation and configuration were carried out by the Principal Investigator of the CALLISTO, Eng.~Christian Monstein, with the help of Drs.~Kathiravan and Javier during the COSPAR CBW. The authors thank Dr.~Kyung-Suk Cho for his guidance in the analysis. The workshop at Samarkand State University along with the installation of CALLISTO was proposed and supported under the India-Uzbekistan joint projects INT-UZBEK/P-15 and UZB-IND-2021-95. We thank Fachhochschule Nordwestschweiz (FHNW), Institute for Data Science in Brugg/Windisch, Switzerland, for hosting the e-Callisto network. We acknowledge the use of data from the STEREO, SOHO, SDO and GOES spacecraft, ORFEES spectrograph of the Observatoire de Paris and the CALLISTO station at BIR (Ireland). STEREO is the third mission in NASA's Solar Terrestrial Probes program and SOHO is a project of international cooperation between ESA and NASA. The SOHO/LASCO CME catalog is generated and maintained at the CDAW Data Center by NASA and The Catholic University of America in cooperation with the Naval Research Laboratory. This research did not receive any specific grant from funding agencies in the public, commercial, or not-for-profit sectors. During the preparation of this work the authors used Claude in order to assist with language editing. After using this tool, the authors reviewed and edited the content as needed and take full responsibility for the content of the published article.

\section*{\texorpdfstring{Data availability}{Data availability}}The CALLISTO data are available from the e-CALLISTO archive (\url{https://soleil.i4ds.ch/solarradio/}), the ORFEES data from the Nan\c{c}ay radio solar database (\url{https://rsdb.obs-nancay.fr/}), the STEREO/SECCHI data from the STEREO Science Center (\url{https://stereo-ssc.nascom.nasa.gov/}), the CME catalogue from the CDAW Data Center (\url{https://cdaw.gsfc.nasa.gov/}) and the GOES data from NOAA/NCEI.

\bibliographystyle{cas-model2-names}
\bibliography{references}

\end{document}